\documentclass[runningheads]{llncs}
\usepackage[T1]{fontenc}
\usepackage{newtxtext}       %
\usepackage[varvw]{newtxmath}       

\usepackage{graphicx}

\usepackage{tcolorbox}
\usepackage{tikz}
\usetikzlibrary{arrows.meta,positioning}
\usepackage[colorlinks=true,citecolor=blue]{hyperref}
\newcommand{\redcite}[1]

\usetikzlibrary{decorations.pathreplacing,calligraphy}

\newcommand{\mrss}{{\sc Multidimensional Relaxed Subset Sum}}
\begin{document}
\title{Revisiting the Parameterized Complexity of \\ Offensive Alliance}
\titlerunning{Revisiting the Parameterized Complexity of Offensive Alliance}
%
\author{Sangam Balchandar Reddy%
\hspace{2pt}%
\href{https://orcid.org/0000-0002-5848-3821}{%
\includegraphics[height=1.75ex]{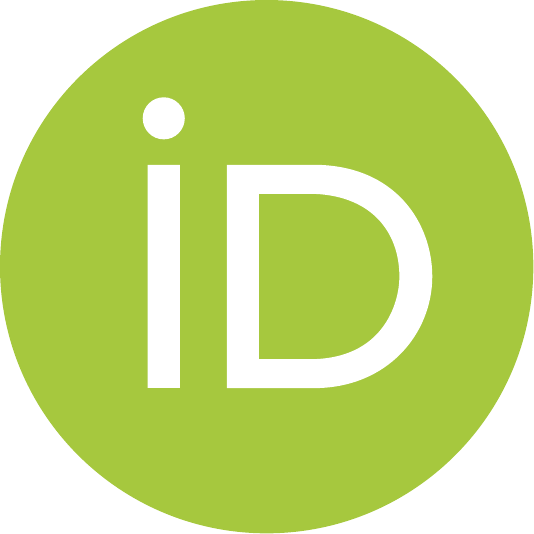}}}
\authorrunning{S. B. Reddy}
%
\institute{Department of Computer Science and Engineering, Indian Institute of Technology Hyderabad.\\
\email{balchandar.reddy@prjt.cse.iith.ac.in}}
\maketitle              
\begin{abstract}
Given a graph $G = (V, E)$, a nonempty vertex subset $A \subseteq V$ is an \textit{offensive alliance} if every vertex $v\in N(A)$ has strictly more neighbours in $A$ than in $V\setminus A$. The objective of the \textsc{Offensive Alliance} problem is to compute an \textit{offensive alliance} of minimum size. The parameterized complexity of the problem has been well studied. The problem is known to be W[1]-hard parameterized by feedback vertex set number and admits FPT algorithms for vertex cover number and neighbourhood diversity. In this paper, we resolve two open questions posed by Gaikwad and Maity~\cite{gm} regarding the parameterized complexity of the problem with respect to twin cover number and distance to cluster. In particular, we show that the problem is W[1]-hard parameterized by distance to cluster, and present an FPT algorithm that runs in $\mathcal{O}^*(2^{2^{\mathcal{O}(t)}})$ time, where $t$ is the twin cover number. In addition, we present an FPT algorithm that runs in $\mathcal{O}^*(4^f)$ time, where $f$ is the feedback edge set number.

\end{abstract}
\section{Introduction}\label{sec:intro}

Kristiansen, Hedetniemi, and Hedetniemi introduced the notions of defensive and offensive alliances in graphs~\cite{khh}. A defensive alliance is a set of vertices in which each vertex, with the support of its neighbours in the alliance, can defend
itself against an attack by its neighbours outside the alliance. On the other hand, an offensive alliance is a set of vertices that can successfully attack each vertex on its boundary by outnumbering its neighbours outside the alliance.

Let $G=(V,E)$ be a graph. The \emph{boundary} of a vertex subset $A\subseteq V$, denoted by $\partial(A)$, is the set of vertices in $V\setminus A$ having at least one neighbour in $A$. Thus, $\partial(A)=N(A)$. A nonempty set $A\subseteq V$ is a \emph{defensive alliance} if every vertex $u\in A$ satisfies $|N(u)\cap A|+1\geq |N(u)\setminus A|$. On the other hand, a nonempty set $A\subseteq V$ is an \emph{offensive alliance} if every vertex $u\in\partial(A)$ satisfies $|N(u)\cap A|\geq |N(u)\setminus A|+1$. Thus, for an offensive alliance $A$, every boundary vertex of degree $r$ requires at least $\lfloor r/2\rfloor+1$ neighbours in $A$.

We formally define the decision version of the \textsc{Offensive Alliance} (OA) problem as follows.
\begin{tcolorbox} [title = \textsc{Offensive Alliance}]
\textbf{Input.} An undirected graph $G$ and a positive integer $k$.\newline
\textbf{Output.} Yes, if there is an \textit{offensive alliance} for $G$ of size at most $k$; No, otherwise.
\end{tcolorbox}

The optimization version of the problem asks for an offensive alliance of minimum size. The decision version of the problem is NP-complete even on bipartite graphs and on split graphs~\cite{gm}.

Observe that the OA problem is polynomial time solvable on cluster graphs. If $G$ is a disjoint union of cliques, a minimum offensive alliance can be obtained by selecting $\lceil r/2\rceil$ vertices from a smallest clique component of order $r$. Indeed, if an offensive alliance $A$ intersects a clique component $C$ of order $m$, then every vertex of $C\setminus A$ belongs to $\partial(A)$ and has exactly $|C\cap A|$ neighbours in $A$. Consequently, $|C\cap A|\geq\lceil m/2\rceil$. This naturally leads to the question of whether the problem is fixed-parameter tractable parameterized by distance to cluster.

\paragraph{Previous work.}
The parameterized complexity of the OA problem has been studied with respect to several structural parameters. Fernau and Raible~\cite{fr} proved that the problem is fixed-parameter tractable (FPT) parameterized by the solution size $k$. The problem admits an $\mathcal{O}^*(2^{\mathcal{O}(k\log k)})$-time algorithm. Gaikwad and Maity~\cite{gm} established a matching lower bound by showing that the problem cannot be solved in $\mathcal{O}^*(2^{o(k\log k)})$ time unless the Exponential Time Hypothesis (ETH) fails. Kiyomi and Otachi~\cite{ko} proved that the problem is FPT parameterized by vertex cover number and polynomial time solvable on graphs of bounded clique-width.

Gaikwad, Maity and Tripathi~\cite{gmt} proved that the problem is FPT parameterized by neighbourhood diversity and domino treewidth. Reddy and Kare~\cite{rk} presented FPT algorithms for the combined parameters twin cover number and the number of cliques outside the twin cover, and twin cover number and the size of the largest clique outside the twin cover. Later, Gaikwad and Maity~\cite{gm} improved the running time of the FPT algorithm parameterized by vertex cover number to $\mathcal{O}^*(q^{\mathcal{O}(q)})$, where $q$ is the vertex cover number of the input graph. They also proved that the problem is FPT parameterized by vertex integrity and $\mathrm{W}[1]$-hard parameterized by
feedback vertex set number, treewidth, pathwidth and treedepth.

Gaikwad and Maity~\cite{gm} and Reddy and Kare~\cite{rktr} explicitly posed the parameterized complexity of the OA problem with respect to twin cover number and distance to cluster as open questions.

\paragraph{Our results.}
Twin cover number and distance to cluster are natural generalizations of the vertex cover number. Observe that deleting a vertex cover leaves an independent set, whereas deleting a twin cover leaves a disjoint union of cliques in which all the vertices of each clique have the same neighbourhood in the twin cover. Deleting a cluster deletion set also leaves a disjoint union of cliques. However, the vertices of each clique may have different neighbourhoods in the deletion set. This motivates us to investigate whether the fixed-parameter tractability of the OA problem with respect to vertex cover number extends to these two parameters.

Furthermore, the OA problem is polynomial time solvable on trees and is $\mathrm{W}[1]$-hard parameterized by feedback vertex set number~\cite{gm}. Since both feedback vertex set number and feedback edge set number measure how far a graph is from being a forest, it is natural to investigate the parameterized complexity of the problem with respect to feedback edge set number.

In this paper, we resolve both open questions on the \textsc{Offensive Alliance} problem posed in~\cite{gm,rktr} and obtain the following results.

\begin{itemize}
    \item We prove that the problem is $\mathrm{W}[1]$-hard parameterized by distance to cluster.

    \item We present an FPT algorithm for the problem that runs in $\mathcal{O}^*(2^{2^{\mathcal{O}(t)}})$ time, where $t$ is the twin cover number of the input graph.

    \item We also present an FPT algorithm that runs in $\mathcal{O}^*(4^f)$ time, where $f$ is the feedback edge set number of the input graph.
\end{itemize}

\paragraph{Organization of the paper.}
In Section~\ref{sec:pre}, we introduce the definitions and notation used throughout the paper. In
Section~\ref{sec:hard}, we establish the $\mathrm{W}[1]$-hardness of the problem parameterized by distance to cluster. In Section~\ref{sec:alg}, we present FPT algorithms parameterized by the twin cover number and the feedback edge set number. In Section~\ref{sec:conclude}, we conclude with some open questions.
\section{Preliminaries}\label{sec:pre}

\noindent Let $G=(V,E)$ be a finite, simple, undirected graph and let $n=|V|$. For a vertex $u\in V$, its open neighbourhood is denoted by $N(u)=\{v\in V:uv\in E\}$, its closed neighbourhood by $N[u]=N(u)\cup\{u\}$ and its degree by $d_G(u)=|N(u)|$. For a vertex subset $Q\subseteq V$, its open neighbourhood is denoted by $N(Q)=(\bigcup_{u\in Q}N(u))\setminus Q$. We write $G-Q$ for the subgraph of $G$ induced by $V\setminus Q$. For an edge subset $F\subseteq E$, we write $G-F$ for the graph $(V,E\setminus F)$. The order of a graph is the number of vertices in it. A clique of order $r$ is denoted by $K_r$.

Two distinct vertices $u,v\in V$ are called \emph{true twins} if $N[u]=N[v]$. A maximal set of vertices having identical closed neighbourhoods is called a \emph{twin class}. Observe that every twin class induces a clique. We also include singleton classes as twin classes.

For a positive integer $r$, we use $[r]$ to denote $\{1,\ldots,r\}$. Apart from this, we use standard graph-theoretic notation as given in West~\cite{WEST}.

\medskip
\noindent\emph{Parameterized complexity.}
A parameterized problem is said to be fixed-parameter tractable (FPT) with respect to a parameter $k$ if it admits an algorithm that solves every instance $I$ in $f(k)|I|^{\mathcal{O}(1)}$ time, where $f$ is a computable function. The notation $\mathcal{O}^*(f(k))$ is used to suppress polynomial factors in the time complexity.

A parameterized reduction from a problem $\Pi_1$ to a problem $\Pi_2$ transforms an instance $(I,k)$ of $\Pi_1$ into an equivalent instance $(I',k')$ of $\Pi_2$ in $f(k)|I|^{\mathcal{O}(1)}$ time such that $k'\leq g(k)$, where $f$ and $g$ are computable functions. To establish $\mathrm{W}[1]$-hardness of a problem, it suffices to provide a parameterized reduction from a $\mathrm{W}[1]$-hard problem. For more details on parameterized complexity, we refer the reader to Cygan et al.~\cite{MC}.

\medskip
\noindent We now define the structural parameters used in this paper.

\medskip
\noindent\emph{Distance to cluster.}
A graph is called a \emph{cluster graph} if every connected component of the graph is a clique. A vertex subset $D\subseteq V$ is called a \emph{cluster deletion set} if $G-D$ is a cluster graph. The \emph{distance to cluster} of $G$, denoted by $\operatorname{dc}(G)$, is the cardinality of a minimum cluster deletion set of $G$.

\medskip
\noindent\emph{Twin cover number.}
A vertex subset $T\subseteq V$ is called a \emph{twin cover} of $G$ if every edge of $G$ has at least one endpoint in $T$ or its endpoints are true twins~\cite{ganian2015}. The \emph{twin cover number} of $G$, denoted by $\operatorname{tc}(G)$, is the cardinality of a minimum twin cover of $G$. We use $t$ to denote $\operatorname{tc}(G)$.

Observe that every connected component of $G-T$ is a clique whose vertices have identical neighbourhoods in $T$. Thus, every twin cover is a cluster deletion set and hence $\operatorname{dc}(G)\leq\operatorname{tc}(G)$.

\medskip
\noindent\emph{Feedback vertex set number.}
A vertex subset $X\subseteq V$ is called a \emph{feedback vertex set} of $G$ if $G-X$ is a forest. The \emph{feedback vertex set number} of $G$, denoted by $\operatorname{fvs}(G)$, is the cardinality of a minimum feedback vertex set of $G$.

\medskip
\noindent\emph{Feedback edge set number.}
An edge subset $F\subseteq E$ is called a \emph{feedback edge set} of $G$ if $G-F$ is a forest. The \emph{feedback edge set number} of $G$, denoted by $\operatorname{fes}(G)$, is the cardinality of a minimum feedback edge set of $G$. We use $f$ to denote $\operatorname{fes}(G)$.

Observe that choosing one endpoint of each edge of a feedback edge set gives a feedback vertex set of $G$. Hence, $\operatorname{fvs}(G)\leq\operatorname{fes}(G)$.

\medskip
\noindent\emph{Integer linear programming.}
We use the following result of Lenstra~\cite{lenstra1983integer} to establish the fixed-parameter tractability of the OA problem parameterized by twin cover number.

\begin{theorem}[{\cite{lenstra1983integer}}]
\label{th:ilp}
    An integer linear program with $r$ variables can be solved in $2^{\mathcal{O}(r^3)}L^{\mathcal{O}(1)}$ time, where $L$ denotes the encoding length of the integer linear program.
\end{theorem}
\section{W[1]-Hardness Parameterized by Distance to Cluster}\label{sec:hard}
In this section, we study the parameterized complexity of the \textsc{Offensive Alliance} problem parameterized by distance to cluster. We provide a parameterized reduction from the \textsc{Multidimensional Relaxed Subset Sum} (\textsc{MRSS}) problem.
The MRSS problem is defined as follows.
\begin{tcolorbox} [title = \mrss{}]
        \textbf{Input.} An integer $\ell$, a set $S = \{s_1, s_2, \ldots, s_n\}$ of vectors with $s_i \in \mathbb{N}^\ell$ for every $i\in[n]$, a target vector $t \in \mathbb{N}^\ell$ and an integer $m$, with all integers encoded in unary. \newline
        \textbf{Parameter.} $\ell+m$\newline
        \textbf{Output.} Does there exist a subset $S' \subseteq S$ with $|S'| \leq m$ such that $\sum\limits_{s \in S'} s \geq t$?
\end{tcolorbox}
\smallskip
The parameterized complexity of the MRSS problem has been established in the literature as follows.
\begin{theorem}[{\cite[Lemma~4]{GNN}}]
    \label{thm:dc-source}
    \textnormal{\textsc{MRSS}} problem is $\mathrm{W}[1]$-hard parameterized by $\ell+m$.
\end{theorem}

\noindent \textbf{Construction.} Let $(\ell,m,S,t)$ be an instance of the \textsc{MRSS} problem. For each $j\in[\ell]$, let $w_j=\sum\limits_{i=1}^{n}s_i(j)$. If $t(j)>w_j$ for some $j \in [\ell]$, the answer is no. Without loss of generality, we assume that $n\ge m \geq 1$ and $t(j)\le w_j$ for every $j$.

We define
\[
    p=\max\!\left\{2,\max_{i\in[n]}\sum\limits_{j=1}^{\ell}s_i(j)\right\},\qquad
    h=2p-2,\qquad b=nh+2.
\]
We construct an instance
$(G,k)$ of the OA problem with $k=b+mp$ as follows.

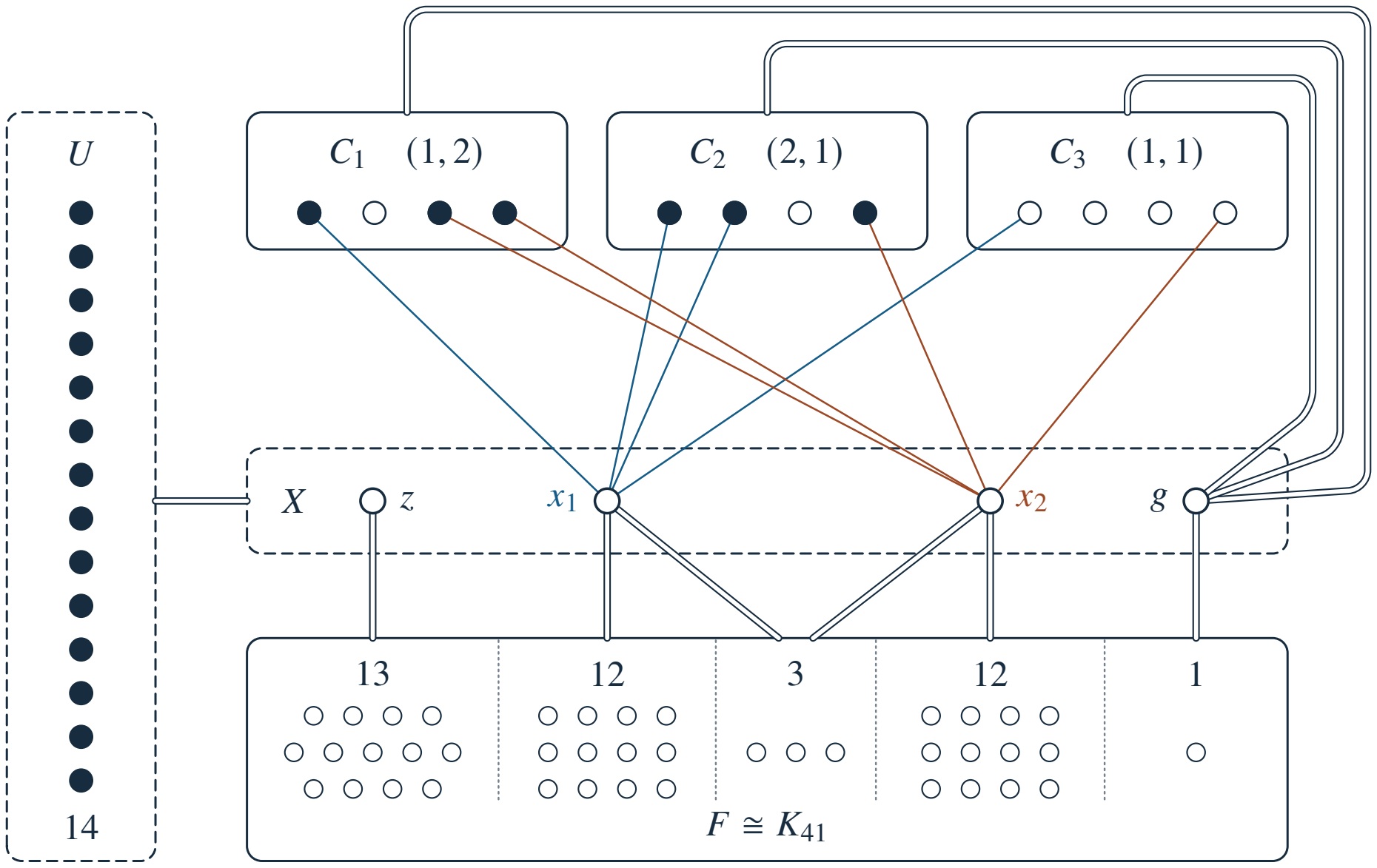
\begin{figure}[tb]
\centering
\begingroup
\definecolor{oaInk}{HTML}{172C3F}
\definecolor{oaOne}{HTML}{165C88}
\definecolor{oaTwo}{HTML}{9D4926}
\resizebox{\linewidth}{!}{%
\begin{tikzpicture}[
    x=1mm,y=1mm,font=\small,text=oaInk,
    line cap=round,line join=round,
    clique/.style={draw=oaInk,line width=.55pt,rounded corners=1.3mm},
    independent/.style={clique,dash pattern=on 2.6pt off 1.7pt},
    joinall/.style={draw=oaInk,double=white,double distance=1.05pt,
                    line width=.39pt,rounded corners=1.7mm},
    edgeone/.style={draw=oaOne,line width=.47pt},
    edgetwo/.style={draw=oaTwo,line width=.47pt},
    part/.style={draw=oaInk!60,densely dotted,line width=.45pt},
    dot/.style={circle,draw=oaInk,fill=white,inner sep=0pt,
                minimum size=1.95mm,line width=.48pt},
    chosen/.style={dot,fill=oaInk},
    check/.style={dot,minimum size=2.15mm,line width=.65pt},
    guard/.style={dot,minimum size=1.58mm,line width=.39pt}
]
\draw[independent] (0,-31.5) rectangle (13,34);
\node at (6.5,30.4) {$U$};
\foreach \i in {0,...,13}{
  \node[chosen] at (6.5,{25.2-3.82*\i}) {};
}
\node[font=\footnotesize] at (6.5,-28.5) {$14$};
\draw[independent] (21,-4.6) rectangle (112,4.6);
\node at (25.1,0) {$X$};
\draw[joinall] (13,0) -- (21,0);
\coordinate (z) at (32,0);
\coordinate (x1) at (52.5,0);
\coordinate (x2) at (86,0);
\coordinate (g) at (104,0);

\draw[clique] (21,-31.5) rectangle (112,-12);
\foreach \x in {43,62,76,96}{
  \draw[part] (\x,-12.2) -- (\x,-26.3);
}
\foreach \cx/\num in {32/13,52.5/12,69/3,86/12,104/1}{
  \node[font=\footnotesize] at (\cx,-15.1) {$\num$};
}

\foreach \y in {-18.8,-25.2}{
  \foreach \col in {0,...,3}{
    \node[guard] at ({32+3.45*(\col-1.5)},\y) {};
  }
}
\foreach \col in {0,...,4}{
  \node[guard] at ({32+3.45*(\col-2)},-22) {};
}
\foreach \cx in {52.5,86}{
  \foreach \row in {0,1,2}{
    \foreach \col in {0,...,3}{
      \node[guard] at ({\cx+3.45*(\col-1.5)},{-18.8-3.2*\row}) {};
    }
  }
}
\foreach \col in {0,1,2}{
  \node[guard] at ({69+3.45*(\col-1)},-22) {};
}
\node[guard] at (104,-22) {};
\node at (66.5,-28.5) {$F\cong K_{41}$};
\draw[joinall] (z) -- (32,-12);
\draw[joinall] (x1) -- (52.5,-12);
\draw[joinall] (x1) -- (67.5,-12);
\draw[joinall] (x2) -- (70.5,-12);
\draw[joinall] (x2) -- (86,-12);
\draw[joinall] (g) -- (104,-12);

\foreach \i/\cx/\a/\b in {1/35/1/2,2/66.5/2/1,3/98/1/1}{
  \draw[clique] ({\cx-14},22) rectangle ({\cx+14},34);
  \node at (\cx,30.4) {$C_{\i}\quad (\a,\b)$};
  \foreach \j in {1,...,4}{
    \coordinate (v-\i-\j) at ({\cx+5.7*(\j-2.5)},25.2);
  }
}
\foreach \i/\j in {1/1,2/1,2/2,3/1}{
  \draw[edgeone] (x1) -- (v-\i-\j);
}
\foreach \i/\j in {1/3,1/4,2/4,3/4}{
  \draw[edgetwo] (x2) -- (v-\i-\j);
}
\foreach \cx/\lane/\bend/\top in {35/119/1/43,66.5/116.6/4.5/40,98/114.2/8/37}{
  \draw[joinall] (g) -- (\lane,\bend) -- (\lane,\top)
                 -- (\cx,\top) -- (\cx,34);
}

\foreach \i in {1,2,3}{
  \foreach \j in {1,...,4}{\node[dot] at (v-\i-\j) {};}
}
\foreach \i/\j in {1/1,1/3,1/4,2/1,2/2,2/4}{
  \node[chosen] at (v-\i-\j) {};
}
\foreach \v in {z,x1,x2,g}{\node[check] at (\v) {};}
\node[right=1.2mm] at (z) {$z$};
\node[left=1.2mm,text=oaOne] at (x1) {$x_1$};
\node[right=1.2mm,text=oaTwo] at (x2) {$x_2$};
\node[left=1.2mm] at (g) {$g$};
\end{tikzpicture}%
}
\endgroup
\caption{Reduced instance of the OA problem for the MRSS instance with $S=\{(1,2),(2,1),(1,1)\}$, $m=2$ and $t=(3,3)$. Solid boxes are cliques and dashed boxes are independent sets. Double lines indicate the presence of all possible edges between the corresponding vertex sets. The vertices colored black form an offensive alliance of size $14+3+3=20$.}
\label{fig:dc-vector}
\end{figure}

\begin{itemize}
    \item We create an independent set $X=\{g,z,x_1,\ldots,x_\ell\}$ and an independent set $U$ of size $b$. For each $x\in X$ and $u\in U$, we add the edge $xu$.

    \item For each $i\in[n]$, we create a clique $C_i$ of order $h$ and make $g$ adjacent to every vertex of $C_i$. Within $C_i$, we choose pairwise disjoint sets $D_{i,1},\ldots,D_{i,\ell}$ with $|D_{i,j}|=s_i(j)$. We make $x_j$ adjacent to every vertex of $D_{i,j}$. Thus, every vertex of $C_i$ is adjacent to $g$ and to at most one of the vertices $x_1,\ldots,x_\ell$.

    \item We create a clique $F$ of order $2k+1$. We make $g$ adjacent to one vertex of $F$, $z$ adjacent to $b-1$ vertices of $F$, and each $x_j$ adjacent to precisely $f_j=b+2t(j)-1-w_j$ vertices of $F$. These subsets of $F$ may overlap. This completes the construction of the reduced instance. See Fig.~\ref{fig:dc-vector} for an illustration.
\end{itemize}

To check that the last step is possible, observe that $w_j\leq nh=b-2$ and $0\leq t(j)\leq w_j$. Since $f_j=b+2t(j)-1-w_j$ and $k\geq b$, we have
\[
    1\leq b-1-w_j\leq f_j\leq b+w_j-1 \leq b+(b-2)-1 \leq 2b-3 < 2b+1 <2k+1.
\]
Thus, for each $j\in[\ell]$, we can choose $f_j$ distinct vertices of $F$ and make them adjacent to $x_j$. In particular, every vertex of $X$ has a neighbour in $F$.

The degrees of the vertices in $X$ are $d_G(g)=b+nh+1=2b-1$, $d_G(z)=b+(b-1)=2b-1$ and $d_G(x_j)=b+w_j+f_j=2\bigl(b+t(j)\bigr)-1$. Let $A$ be an offensive alliance of $G$. If $g$ or $z$ lies on the boundary of $A$, then it must have at least $b$ neighbours in $A$. Likewise, each boundary vertex $x_j$ must have at least $b+t(j)$ neighbours in $A$.

\begin{lemma}\label{lem:dc-forward}
    If $(\ell,m,S,t)$ is a yes-instance of the \textnormal{\textsc{MRSS}} problem, then $G$ has an offensive alliance of size at most $k$.
\end{lemma}
\begin{proof}
    Let $I\subseteq[n]$ be such that $|I|\le m$ and $\sum\limits_{i\in I}s_i(j)\ge t(j)$ for every $j$. For each $i\in I$, choose $P_i\subseteq C_i$ of size exactly $p$ containing $\bigcup\limits_{j \in [\ell]} D_{i,j}$. This is possible because that union has size at most $p$ and $|C_i|\ge p$. Let $A=U\cup\bigcup\limits_{i\in I}P_i$ with $|A|=b+p|I|\le k$. We now verify the offensive alliance condition for every vertex in $\partial(A)$.

    \begin{itemize}
        \item \emph{Set $X$.} Both $z$ and $g$ are adjacent to every vertex of $U$. Since $U\subseteq A$ and $|U|=b$, each has at least $b$ neighbours in $A$ and therefore satisfies the offensive alliance condition.

        For each $j\in[\ell]$, since $D_{i,j}\subseteq P_i$ for every $i\in I$, the vertex $x_j$ has $b+\sum\limits_{i\in I}s_i(j)\ge b+t(j)$ neighbours in $A$. Hence, each $x_j$ satisfies the offensive alliance condition.

        \item \emph{Set $C_i$.} If $i\in I$ and $v\in C_i\setminus P_i$, then $v$ has exactly $p$ neighbours in $A$, namely the vertices of $P_i$. The vertex $v$ has $h-1$ neighbours in $C_i$, is adjacent to $g$, and has at most one neighbour among $x_1,\ldots,x_\ell$. Hence, $d_G(v)\leq h+1$. Since $h=2p-2$, we have  $|N(v)\setminus A|\leq h+1-p=p-1.$
        Thus, $|N(v)\cap A|\geq |N(v)\setminus A|+1$, and hence $v$ satisfies the offensive alliance condition.

        If $i\notin I$, then $C_i$ has no selected vertex and its only external neighbours belong to $X$. Hence, $C_i\cap\partial(A)=\varnothing$.

        \item \emph{Set $F$.} All neighbours of its vertices lie in $F\cup X$, which is disjoint from $A$. Thus, $F\cap\partial(A)=\varnothing$.
    \end{itemize}
    Since every vertex in $\partial(A)$ satisfies the offensive alliance condition, $A$ is an offensive alliance of size at most $k$. \qed
\end{proof}

\begin{lemma}\label{lem:dc-reverse}
    If $G$ has an offensive alliance of size at most $k$, then $(\ell,m,S,t)$
    is a yes-instance of the \textnormal{\textsc{MRSS}} problem.
\end{lemma}
\begin{proof}
    Let $A$ be an offensive alliance with $|A|\le k$ and
    $I=\{i\in[n]:C_i\cap A\ne\varnothing\}$. We first identify the vertices that can belong to $A$ and then bound $|I|$.

    \begin{itemize}
        \item Every vertex of $F$ has degree at
            least $2k$. If such a vertex belonged to $\partial(A)$, it would require at least $k+1$ selected
            neighbours, so $F\cap\partial(A)=\varnothing$. If $A \cap F \neq \varnothing$, some vertex
            of $F$ would remain unselected since $|F|=2k+1>|A|$. That vertex would
            be on the boundary because $F$ is a clique. Hence, $A\cap F=\varnothing$.
            Every vertex of $X$ has a neighbour in $F$, so selecting any vertex of
            $X$ would also put a vertex of $F$ on the boundary. Thus, $A\cap X=\varnothing$.

        \item Suppose $A\cap U=\varnothing$. Since
            $A$ is nonempty, it contains a vertex of a vector clique, placing $g$
            on its boundary. All selected neighbours of $g$ would then come from
            the $nh=b-2$ vector-clique vertices, fewer than the required $b$. Hence
            $A \cap U \neq \varnothing$. This puts $z$ on the boundary. Its only neighbours outside
            $F$ are the $b$ vertices of $U$. Since $z$ needs at least $b$ neighbours in $A$, we obtain
            $U\subseteq A$.

        \item For an $i\in I$, let
            $r_i=|A\cap C_i|$. If $r_i=h$, then $r_i\ge p$. Otherwise, take
            $v\in C_i\setminus A$. This vertex is on the boundary and has precisely
            $r_i$ selected neighbours, since all its external neighbours belong to
            $X$. Its $h-1$ clique neighbours and $g$ give $d_G(v)\ge h$. Thus, $2r_i\ge d_G(v)+1\ge h+1=2p-1$.
            Integrality gives $r_i\ge p$. Together with $U\subseteq A$, this yields
            $b+p|I|\le |A|\le k = b+mp$. Therefore, $|I|\le m$.

        \item Every $x_j$ is on the boundary because
            $U\subseteq A$. Its selected neighbours outside $U$ are precisely the
            selected vertices in the sets $D_{i,j}$ for $i\in I$. Hence,
                $b+t(j)\le b+\sum\limits_{i\in I}|A\cap D_{i,j}|
                \le b+\sum\limits_{i\in I}s_i(j)$.
            Thus, $\sum\limits_{i\in I}s_i(j)\ge t(j)$ for every $j$.
    \end{itemize}
    The vectors indexed by $I$ form a solution to the MRSS instance. \qed
\end{proof}

\begin{theorem}\label{thm:dc-conclusion}
    \textnormal{\textsc{Offensive Alliance}} problem is $\mathrm{W}[1]$-hard parameterized by
    distance to cluster.
\end{theorem}
\begin{proof}
    Lemmas~\ref{lem:dc-forward} and~\ref{lem:dc-reverse} establish equivalence. Deleting $X$ leaves the cliques $C_1,\ldots,C_n$, the clique $F$, and one singleton clique for each vertex of $U$. Thus, $X$ is a cluster deletion set of size $\ell+2$, and hence the distance to cluster of $G$ is at most $\ell+2$.

    Since $h=2p-2$, $b=nh+2$, $k=b+mp$ and $m\leq n$, the graph $G$ has $(\ell+2)+b+nh+(2k+1) =\mathcal{O}(\ell+np)$ vertices. As all integers in the MRSS instance are encoded in unary, the graph $G$ can be constructed in polynomial time. The output parameter is bounded by a function of $\ell+m$. The result now
    follows from Theorem~\ref{thm:dc-source}. \qed
\end{proof}
\section{FPT Algorithms}\label{sec:alg}

In this section, we present two FPT algorithms for the \textsc{Offensive Alliance} problem parameterized by the twin cover number and the feedback edge set number, respectively.

\subsection{Twin Cover Number}\label{sec:fpt}
We first establish the fixed-parameter tractability of the problem parameterized by the twin cover number, thereby resolving an open question posed in~\cite{gm,rktr}.

\begin{theorem}\label{th:fpt}
     \textnormal{\textsc{Offensive Alliance}} problem can be solved in $\mathcal{O}^*(2^{2^{\mathcal{O}(t)}})$ time, where $t$ is the twin cover number.
\end{theorem}

\begin{proof}
Let $G=(V,E)$ be the input graph and let $T$ be a minimum twin cover of $G$ of size $t$. By Ganian~\cite[Theorem~4]{ganian2015}, we can compute $T$ in $\mathcal{O}^*(1.2738^t)$ time.

Observe that the vertices of each connected component of $G-T$ are true twins in $G$. We refer to each such component as a \emph{twin class}. Let $\mathcal C_T$ denote the set of twin classes of $G-T$. For each twin class $C\in\mathcal C_T$, all the vertices of $C$ have the same neighbourhood in $T$. We say that $C$ is of \emph{type} $X$ if $N(C)=X$, where $X\subseteq T$. Clearly, there are at most $2^t$ distinct types.

\medskip
\noindent
Let $A$ be a minimum offensive alliance of $G$. We guess a partition $(P,B,Z)$ of $T$, where $P=T\cap A$, $B=T\cap\partial(A)$ and $Z=T\setminus(P\cup B)$. There are at most $3^t$ such guesses. We fix one such guess.

\medskip
\noindent
Consider a twin class $C$ of type $X$ and size $m$. Let $a_X=|X\cap P|$. Since all the vertices of $C$ are true twins, it suffices to determine the number of vertices of $C$ that belong to $A$.

Suppose that $s$ vertices of $C$ belong to $A$. If $s=m$, then no vertex of $C$ belongs to $\partial(A)$. Otherwise, every vertex $u\in C\setminus A$ has exactly $s+a_X$ neighbours in $A$ and $m-1-s+|X|-a_X$ neighbours outside $A$. If $s+a_X=0$, then $u\notin\partial(A)$. Otherwise, $u$ must satisfy the alliance condition, that is, $s+a_X\geq m-1-s+|X|-a_X+1$. Equivalently, $2(s+a_X)\geq m+|X|$.

Thus, an integer $s\in\{0,\ldots,m\}$ is \emph{feasible} for $C$ if and only if
\begin{equation}\label{eq:tc-feasible}
    s=m \quad\text{or}\quad s+a_X=0
    \quad\text{or}\quad 2(s+a_X)\geq m+|X|.
\end{equation}

Let $\lambda_{X,m}$ denote the smallest positive feasible value of $s$. Observe that if $s>0$ is feasible, then every integer between $s$ and $m$ is also feasible. Hence, the set of feasible positive integers is the integer interval $[\lambda_{X,m},m]$.

We call a twin class \emph{small} if its size is at most $3t+2$ and \emph{large} otherwise. We choose this threshold
because, for every large twin class of type $X$ and size $m$, we have
\begin{equation}\label{eq:tc-threshold}
    \lambda_{X,m}
    \leq \left\lceil\frac{m+t}{2}\right\rceil
    \leq \frac{m+t+1}{2}
    \leq \frac{2m}{3}.
\end{equation}
To see the first inequality, observe that the condition $2(s+a_X)\geq m+|X|$ in Equation~\eqref{eq:tc-feasible} is most restrictive when $|X|=t$ and $a_X=0$. Even in this case, selecting $\left\lceil\frac{m+t}{2}\right\rceil$ vertices from the twin class is sufficient. Since $\lambda_{X,m}$ is the smallest positive feasible value of $s$, the first inequality follows. The last inequality follows from $m\geq 3t+3$.

\medskip
\noindent \textbf{Small twin classes.}
For each type $X\subseteq T$ and each $m\in\{1,\ldots,3t+2\}$, let $q_{X,m}$ denote the number of twin classes of type $X$ and size $m$.

We define an integer variable $z_{X,m}$ denoting the number of these twin classes having at least one vertex in $A$.

Since we can select any number of vertices between $\lambda_{X,m}$ and $m$ from each of these $z_{X,m}$ twin classes, the total number of vertices selected from them can be any integer between $\lambda_{X,m}z_{X,m}$ and $mz_{X,m}$.

\medskip
\noindent \textbf{Large twin classes.}
Fix a type $X\subseteq T$. Let $C_1,\ldots,C_q$ be the large twin classes of type $X$. For each $i\in[q]$, let $m_i=|C_i|$ and let $F_i$ denote the set of feasible selection sizes for $C_i$ obtained using Equation~\eqref{eq:tc-feasible}.

We first compute all possible numbers of vertices that can be selected from these twin classes together. Using dynamic programming, we set $D_0=\{0\}$ and, for each $i\in[q]$, we compute $D_i=\{a+s:a\in D_{i-1},\ s\in F_i\}$.
Thus, $D_i$ contains all possible totals for the first $i$ twin classes. Since $D_i\subseteq\{0,\ldots,n\}$, we can compute $D_q$ in polynomial time. We store a predecessor for each entry to recover the individual selection sizes.

We now show that the positive integers in $D_q$ form $O(1+\log n)$ maximal intervals of consecutive integers. If $q=0$, then $D_q=\{0\}$ and the claim holds trivially. Suppose that $q\geq 1$. Consider a maximal interval $[l,u]$ of positive integers in $D_q$ and a selection attaining $u$. Every twin class contributing to this selection must be selected in its entirety. Otherwise, we could select one more vertex and obtain $u+1$, contradicting the maximality of $[l,u]$.

Let $J\subseteq[q]$ denote the set of indices of the twin classes contributing to this selection. By varying the number of selected vertices in each $C_i$, $i\in J$, we obtain every integer from $\sum\limits_{i\in J}\lambda_{X,m_i}$ to $\sum\limits_{i\in J}m_i=u$. Hence, by Equation~\eqref{eq:tc-threshold}, we have
\[
    l\leq\sum\limits_{i\in J}\lambda_{X,m_i}
    \leq\frac{2}{3}\sum\limits_{i\in J}m_i
    =\frac{2u}{3}.
\]
Let $[l',u']$ be the next maximal interval. Since $l'>u$, we have
\[
    u'\geq\frac{3l'}{2}>\frac{3u}{2}.
\]
Thus, the upper endpoints of successive intervals increase by a factor of at least $3/2$. Let $u_1,\ldots,u_h$ denote the upper endpoints of these intervals in increasing order. Since $u_1\geq 1$ and $u_h\leq n$, we have
\[
    n\geq u_h\geq \left(\frac{3}{2}\right)^{h-1}u_1
    \geq \left(\frac{3}{2}\right)^{h-1}.
\]
Taking logarithms on both sides, we obtain $h\leq 1+\log_{3/2}n$. Hence, there are $O(1+\log n)$ such intervals.

For each type $X$, we guess one such interval $[L_X,U_X]$. If $0\in D_q$, we also consider $[0,0]$ as a possible guess. If there are no large twin classes of type $X$, we set $L_X=U_X=0$.

\medskip
\noindent \textbf{Integer linear programming.}
For each type $X\subseteq T$, we introduce a nonnegative integer variable $y_X$ denoting the total number of vertices selected from all the twin classes of type $X$. Each of these vertices contributes one selected neighbour to every vertex of $X$.

We minimise
\[
    |P|+\sum\limits_{X\subseteq T}y_X
\]
subject to the following constraints.

For each $X\subseteq T$ and $m\in[3t+2]$, we impose
\begin{equation}\label{eq:tc-small}
    0\leq z_{X,m}\leq q_{X,m}.
\end{equation}

Observe that, by Equation~\eqref{eq:tc-feasible}, selecting
zero vertices from a twin class of type $X$ and size $m$
is infeasible if and only if $0<2a_X<m+|X|$. In this case,
every such twin class must contain at least one vertex
of $A$. Thus, for each $X\subseteq T$ and $m\in[3t+2]$
such that $0<2a_X<m+|X|$, we impose
\begin{equation}\label{eq:tc-mandatory}
    z_{X,m}=q_{X,m}.
\end{equation}

For each $X\subseteq T$, we impose
\begin{equation}\label{eq:tc-lower}
    y_X\geq L_X+
    \sum\limits_{m=1}^{3t+2}\lambda_{X,m}z_{X,m}
\end{equation}
and
\begin{equation}\label{eq:tc-upper}
    y_X\leq U_X+
    \sum\limits_{m=1}^{3t+2}mz_{X,m}.
\end{equation}

For each vertex $v\in B$, we impose
\begin{equation}\label{eq:tc-boundary}
    |N(v)\cap P|+
    \sum\limits_{\substack{X\subseteq T\\v\in X}}y_X
    \geq
    \left\lfloor\frac{d_G(v)}{2}\right\rfloor+1.
\end{equation}

For each vertex $v\in Z$, we impose
\begin{equation}\label{eq:tc-zero}
    |N(v)\cap P|+
    \sum\limits_{\substack{X\subseteq T\\v\in X}}y_X=0.
\end{equation}

Finally, to ensure that $A$ is nonempty, we impose
\begin{equation}\label{eq:tc-nonempty}
    |P|+\sum\limits_{X\subseteq T}y_X\geq 1.
\end{equation}

\medskip
\noindent \textbf{Correctness.}
Consider the guess corresponding to the partition of $T$ induced by $A$ and the intervals containing the numbers of vertices selected from the large twin classes of each type. Setting the variables $z_{X,m}$ and $y_X$ according to their respective definitions satisfies Equations~\eqref{eq:tc-small}--\eqref{eq:tc-nonempty}. Thus, we obtain a feasible solution to the ILP with objective value $|A|$.

Conversely, consider a feasible solution to the ILP. We initialise $A=P$. By Equation~\eqref{eq:tc-small}, for each type $X$ and size $m\in[3t+2]$, we can choose any $z_{X,m}$ small twin classes of type $X$ and size $m$ from which to select at least one vertex. By Equation~\eqref{eq:tc-mandatory}, selecting zero vertices from each of the remaining small twin classes is feasible.

From each chosen small twin class of type $X$ and size $m$, we can select any number of vertices between $\lambda_{X,m}$ and $m$. Furthermore, we can select any number of vertices between $L_X$ and $U_X$ from all the large twin classes of type $X$ together. Since the sum of integer intervals is an integer interval, Equations~\eqref{eq:tc-lower} and~\eqref{eq:tc-upper} ensure that we can select exactly $y_X$ vertices from the twin classes of type $X$. We recover the individual selection sizes for the large twin classes by tracing the predecessors in the dynamic programming table. From each twin class, we include in $A$ any subset of the prescribed size.

By Equation~\eqref{eq:tc-feasible}, every vertex in $\partial(A)\setminus T$ satisfies the offensive alliance condition. Equation~\eqref{eq:tc-boundary} ensures that every vertex of $B$ belongs to $\partial(A)$ and satisfies the offensive alliance condition. Equation~\eqref{eq:tc-zero} ensures that $\partial(A)\cap Z=\varnothing$. Since $A\cap T=P$, we have $\partial(A)\cap T=B$. Furthermore, Equation~\eqref{eq:tc-nonempty} ensures that $A$ is nonempty. Hence, $A$ is an offensive alliance of $G$ whose size is equal to the objective value of the ILP.

Thus, taking the minimum objective value over all feasible guesses gives the size of a minimum offensive alliance of $G$.

\medskip
\noindent \textbf{Running time.}
There are at most $3^t$ ways of guessing the partition $(P,B,Z)$ of $T$. Since there are at most $2^t$ types and $O(1+\log n)$ intervals for each type, the total number of guesses is at most $3^t\bigl(c(1+\ln n)\bigr)^{2^t}$, where $c$ is a constant. For every integer $b\geq 1$, we have $1+\ln n\leq b+\ln n\leq b n^{1/b}$. Taking $b=2^t$, we obtain $3^t\bigl(c(1+\ln n)\bigr)^{2^t} \leq 3^t(c2^t)^{2^t}n$.

For each guess, we introduce at most $(3t+2)2^t$ variables of the form $z_{X,m}$ and $2^t$ variables of the form $y_X$. Thus, the total number of ILP variables is at most $r=(3t+3)2^t=2^{O(t)}$. Furthermore, the number of constraints is $2^{\mathcal{O}(t)}$. Since all coefficients and right-hand side values have absolute value at most $O(n)$, each of them can be encoded using $O(\log(n+1))$ bits. Hence, the total encoding length of the ILP is $L=2^{O(t)}\log(n+1)$. By Theorem~\ref{th:ilp}, the ILP can be solved in $\mathcal{O}^*(2^{O(r^3)})$ time. Taking the minimum over all feasible guesses gives a minimum offensive alliance in $\mathcal{O}^*(2^{2^{O(t)}})$ time. \qed
\end{proof}
\subsection{Feedback Edge Set Number}\label{sec:fes}

We now show that the problem is FPT parameterized by the feedback edge set number. This result complements the known $\mathrm{W}[1]$-hardness of the problem parameterized by the feedback vertex set number~\cite{gm}.

\begin{theorem}\label{th:fes}
    \textsc{Offensive Alliance} problem can be solved in $\mathcal{O}^*(4^f)$ time, where $f$ is the feedback edge set number.
\end{theorem}

\begin{proof}
Let $G=(V,E)$ be the input graph and let $F\subseteq E$ be a minimum feedback edge set of $G$ of size $f$. We can compute $F$ in $\mathcal{O}(|V|+|E|)$ time by computing a spanning forest of $G$ and taking all the edges outside the spanning forest. Let $H=G-F$ and let $X$ denote the set of endpoints of the edges in $F$. Clearly, $|X|\leq 2f$.

Let $A$ be a minimum offensive alliance of $G$. We guess the subset $S=X\cap A$ in at most $2^{2f}$ ways. We fix one such guess. For each vertex $v\in V$, let $a(v)=|\{u\in S:uv\in F\}|.$ Thus, $a(v)$ denotes the number of neighbours of $v$ in $A$ contributed by the edges in $F$. In particular, $a(v)=0$ for every $v\in V\setminus X$.

To ensure that the offensive alliance is nonempty, we guess a vertex $w\in V$ that belongs to $A$. We discard the guess if $w\in X\setminus S$.

\medskip
\noindent \textbf{Dynamic programming.}
We root each tree of $H$ at an arbitrary vertex. For each vertex $v\in V$, let $H_v$ denote the subtree rooted at $v$ and let $C(v)$ denote the set of children of $v$ in $H$.

For each vertex $v\in V$ and $b,c\in\{0,1\}$, we define $DP[v,b,c]$ to be the minimum number of vertices selected from $V(H_v)$ such that the following conditions hold.
\begin{itemize}
    \item The vertex $v$ belongs to $A$ if and only if $b=1$.
    \item The parent of $v$ belongs to $A$ if and only if $c=1$.
    \item The selection is consistent with the guess $S$, and $w$ is selected whenever $w\in V(H_v)$.
    \item Every vertex in $V(H_v)\cap\partial(A)$ satisfies the offensive alliance condition in $G$.
\end{itemize}
For a root vertex, we consider only $c=0$. If no such selection exists, we set $DP[v,b,c]=\infty$.

We say that $b$ is consistent with the guess if $b=1$ whenever $v\in S\cup\{w\}$ and $b=0$ whenever $v\in X\setminus S$. For every inconsistent value of $b$, we set $DP[v,b,c]=\infty$.

For each vertex $v\in V$, let
\[
    \lambda(v)=\left\lfloor\frac{d_G(v)}{2}\right\rfloor+1.
\]
Observe that every vertex $v\in\partial(A)$ requires at
least $\lambda(v)$ neighbours in $A$.

\medskip
\noindent \textbf{Leaf vertices.}
Let $v$ be a leaf of a rooted tree in $H$ and suppose that $b$ is consistent with the guess. Since $v$ has no children, the number of neighbours of $v$ in $A$ is $a(v)+c$. Thus,
\[
    DP[v,b,c]=
    \begin{cases}
        b, & \text{if } b=1 \text{ or } a(v)+c=0
        \text{ or } a(v)+c\geq\lambda(v),\\
        \infty, & \text{otherwise}.
    \end{cases}
\]
The same recurrence holds for an isolated vertex of $H$ with $c=0$.

\medskip
\noindent \textbf{Internal vertices.}
Let $v$ be an internal vertex with $C(v)=\{u_1,\ldots,u_q\}$. Suppose that the entries of the dynamic programming table have already been computed for all the children of $v$. Fix $b,c\in\{0,1\}$ such that $b$ is consistent with the guess.

For each $i\in\{0,\ldots,q\}$ and $j\in\{0,\ldots,i\}$, let $M_i(j)$ denote the minimum number of vertices selected from the subtrees rooted at $u_1,\ldots,u_i$ such that exactly $j$ vertices among $u_1,\ldots,u_i$ belong to $A$, given that the membership of $v$ in $A$ is determined by $b$.

We initialise $M_0(0)=0$ and set $M_i(j)=\infty$ whenever $j<0$ or $j>i$. For each $i\in[q]$ and $0\leq j\leq i$, we compute
\[
    M_i(j)=\min\left\{
    \begin{array}{l}
        M_{i-1}(j)+DP[u_i,0,b],\\
        M_{i-1}(j-1)+DP[u_i,1,b]
    \end{array}
    \right\}.
\]
The first term corresponds to the case when $u_i\notin A$ and the second term corresponds to the case when $u_i\in A$.

Suppose that exactly $j$ children of $v$ belong to $A$. Then $v$ has exactly $a(v)+c+j$ neighbours in $A$. If $b=1$, then $v\notin\partial(A)$. Otherwise, either $v$ has no neighbour in $A$ or it must have at least $\lambda(v)$ neighbours in $A$.

Accordingly, let
\[
    J_{v,b,c}=\{j\in\{0,\ldots,q\}:
    b=1 \text{ or } a(v)+c+j=0
    \text{ or } a(v)+c+j\geq\lambda(v)\}.
\]
We compute
\[
    DP[v,b,c]=b+\min\limits_{j\in J_{v,b,c}}M_q(j),
\]
where the minimum over an empty set is $\infty$.

Let $r_1,\ldots,r_h$ denote the roots of the trees in $H$. For the fixed guesses $S$ and $w$, the minimum size of an offensive alliance consistent with these guesses is
\[
    \sum\limits_{i=1}^{h}
    \min\{DP[r_i,0,0],DP[r_i,1,0]\}.
\]
We take the minimum over all possible guesses of $S$ and $w$.

\medskip
\noindent \textbf{Correctness.}
We prove the correctness of the dynamic programming algorithm by induction on the height of the subtree rooted at $v$.

Let $v$ be a leaf. Since $v$ has no children, its selected neighbours are precisely its parent, if selected, and the $a(v)$ neighbours contributed by the edges in $F$. Thus, if $v\notin A$, then $v$ either has no neighbour in $A$ or requires at least $\lambda(v)$ neighbours in $A$. Hence, the recurrence for leaf vertices is correct.

Now, let $v$ be an internal vertex and assume that the entries of the dynamic programming table are correctly computed for all its children. Observe that the membership of every endpoint of an edge in $F$ is determined by the guess $S$. Hence, once the membership of $v$ is fixed, the selections in the subtrees rooted at its children can be computed independently.

By the induction hypothesis, $DP[u_i,0,b]$ and $DP[u_i,1,b]$ give the minimum feasible selection sizes in the subtree rooted at $u_i$, depending on whether $u_i$ is selected or not. Thus, $M_q(j)$ gives the minimum number of vertices selected from the subtrees rooted at the children of $v$ when exactly $j$ children of $v$ are selected.

Since $v$ has exactly $a(v)+c+j$ neighbours in $A$, restricting $j$ to $J_{v,b,c}$ ensures that the offensive alliance condition is satisfied whenever $v\in\partial(A)$. Adding $b$ accounts for the membership of $v$ in $A$. Hence, $DP[v,b,c]$ is correctly computed.

For each root $r_i$, there is no parent and hence $c=0$. Since the membership of every endpoint of an edge in $F$ is fixed, we can combine the solutions obtained for all the trees of $H$. Furthermore, the selection of $w$ ensures that the resulting offensive alliance is nonempty. Since we consider all possible guesses of $S$ and $w$, the algorithm computes a minimum offensive alliance of $G$.

\medskip
\noindent \textbf{Running time.}
There are at most $2^{2f}=4^f$ possible guesses for $S$ and at most $n$ choices for $w$. For each vertex $v$, there are at most four entries in the dynamic programming table. For each such entry, the auxiliary table contains $\sum\limits_{i=0}^{|C(v)|}(i+1) =\mathcal{O}((|C(v)|+1)^2)$ entries, each of which can be computed in constant time. Since
$\sum\limits_{v\in V}|C(v)|\leq n-1$, the dynamic programming table can be computed in $\mathcal{O}(n^2)$ time for each pair of guesses. Thus, the total running time of the algorithm is $\mathcal{O}(4^f n^3)$, which is $\mathcal{O}^*(4^f)$. \qed
\end{proof}

\section{Conclusion}\label{sec:conclude}
In this paper, we resolved two open questions posed in~\cite{gm,rktr} by showing that the \textsc{Offensive Alliance} problem is $\mathrm{W}[1]$-hard parameterized by distance to cluster and is FPT parameterized by the twin cover number. We also presented an $\mathcal{O}^*(4^f)$-time algorithm, where $f$ is the feedback edge set number of the input graph.

An interesting direction for future work is to investigate whether the \textsc{Offensive Alliance} problem admits a single-exponential time algorithm parameterized by the twin cover number. It would also be interesting to determine the parameterized complexity of the problem with respect to modular-width, distance to co-cluster, distance to a star forest and distance to a disjoint union of paths.

\vspace{10mm}
\noindent \textbf{Acknowledgments.} The author thanks Dr. Anjeneya Swami Kare for his guidance on the closely related \textsc{Defensive Alliance} problem and Dr. Rogers Mathew for a helpful discussion on a result presented in this paper.

The author acknowledges financial support from the Anusandhan National Research Foundation (ANRF), Government of India, through the National Post-Doctoral Fellowship (N-PDF), File No. PDF/2026/007595.

\medskip
\noindent
\textbf{AI Use Statement:}
The author studied alliances in graphs as part of his doctoral research. The main ideas and results presented in this paper are the author's own. The author used ChatGPT (GPT-6.2 Astra) to assist in refining the proofs, preparing the figure and improving the grammar and clarity of the manuscript. The author independently verified all results and takes full responsibility for the accuracy and scientific validity of the paper.

%
%
\bibliographystyle{splncs04}
\bibliography{references}

\begin{thebibliography}{10}
\providecommand{\url}[1]{\texttt{#1}}
\providecommand{\urlprefix}{URL }
\providecommand{\doi}[1]{https://doi.org/#1}

\bibitem{MC}
Cygan, M., Fomin, F.V., Kowalik, L., Lokshtanov, D., Marx, D., Pilipczuk, M., Pilipczuk, M., Saurabh, S.: Parameterized Algorithms. Springer, Switzerland (2015). \doi{10.1007/978-3-319-21275-3}

\bibitem{fr}
Fernau, H., Raible, D.: Alliances in graphs: A complexity-theoretic study. In: SOFSEM 2007: Theory and Practice of Computer Science, Proceedings Volume II. pp. 61--70. Institute of Computer Science AS CR, Prague (2007)

\bibitem{gm}
Gaikwad, A., Maity, S.: Offensive alliances in graphs. Theoretical Computer Science  \textbf{989},  114401 (2024). \doi{10.1016/j.tcs.2024.114401}

\bibitem{gmt}
Gaikwad, A., Maity, S., Tripathi, S.K.: Parameterized complexity of defensive and offensive alliances in graphs. In: Goswami, D., Hoang, T.A. (eds.) Distributed Computing and Internet Technology (ICDCIT 2021). Lecture Notes in Computer Science, vol. 12582, pp. 175--187. Springer, Cham (2021). \doi{10.1007/978-3-030-65621-8_11}

\bibitem{ganian2015}
Ganian, R.: Improving vertex cover as a graph parameter. Discrete Mathematics \& Theoretical Computer Science  \textbf{17}(2),  77--100 (2015). \doi{10.46298/dmtcs.2136}

\bibitem{GNN}
Ganian, R., Klute, F., Ordyniak, S.: {On Structural Parameterizations of the Bounded-Degree Vertex Deletion Problem}. {Algorithmica}  \textbf{83}(1),  297--336 (2021). \doi{10.1007/s00453-020-00758-8}

\bibitem{ko}
Kiyomi, M., Otachi, Y.: Alliances in graphs of bounded clique-width. Discrete Applied Mathematics  \textbf{223},  91--97 (2017). \doi{10.1016/j.dam.2017.02.004}

\bibitem{khh}
Kristiansen, P., Hedetniemi, S.M., Hedetniemi, S.T.: Alliances in graphs. Journal of Combinatorial Mathematics and Combinatorial Computing  \textbf{48},  157--177 (2004)

\bibitem{lenstra1983integer}
Lenstra, Jr., H.W.: Integer programming with a fixed number of variables. Mathematics of Operations Research  \textbf{8}(4),  538--548 (1983). \doi{10.1287/moor.8.4.538}

\bibitem{rk}
Reddy, S.B., Kare, A.S.: Structural parameterization of alliance problems. In: Algorithms and Discrete Applied Mathematics (CALDAM 2023). Lecture Notes in Computer Science, vol. 13947, pp. 447--459. Springer, Cham (2023). \doi{10.1007/978-3-031-25211-2_34}

\bibitem{rktr}
Reddy, S.B., Kare, A.S.: On the tractability of defensive alliance problem. Discrete Applied Mathematics  \textbf{380},  116--127 (2026). \doi{10.1016/j.dam.2025.09.008}

\bibitem{WEST}
West, D.B.: Introduction to graph theory. Pearson, Chennai, 2 edn. (2015)

\end{thebibliography}
\end{document}